\documentclass[12pt]{article}

\usepackage{sbc-template}
\usepackage{graphicx,url}
\usepackage[utf8]{inputenc}
\usepackage[english]{babel}

\usepackage{listing}
\usepackage{minted}
\usepackage{xcolor}
\definecolor{LightGray}{gray}{0.97}

\title{
Unlocking Over 100 Million Brazilian Addresses:\\A Geocoding API and Web GIS for CNEFE
}

\author{
André M. Perez\inst{1}, 
Eduardo L. T. Baptista\inst{2}, 
Fernando R. G. Soares\inst{2}
}

\address{
    Independent Consultant\\
    Berlin -- Germany
    \email{andre@andreperez.tech}
    \nextinstitute
    Coordenação-Geral de Operações Censitárias (CGOC)\\
    Instituto Brasileiro de Geografia e Estatística (IBGE)\\
    Rio de Janeiro -- RJ -- Brazil
    \email{\{eduardo.baptista,fernando.soares\}@ibge.gov.br}
}

\begin{document} 

\maketitle

\begin{abstract}
The \textit{Cadastro Nacional de Endereços para Fins Estatísticos} (CNEFE) provides nationwide address data, but its distribution as bulk files requires additional infrastructure for interactive use. This paper presents a geocoding API and web GIS combining CNEFE-specific textual matching with PostgreSQL/PostGIS spatial queries. A shared GeoJSON interface supports forward geocoding, reverse geocoding and area search. Sequential tests using S\~ao Paulo address samples against the national
database of 107 million records yielded 95th-percentile server-side
response times of 25--31~ms for reverse geocoding, 439~ms for area
search and 666--673~ms for forward geocoding, considering successful
requests. Retrieval correctness was 100\% for reverse geocoding and
area search, 99.26\% for canonical forward geocoding and 81.74\%
for forward queries with street-name perturbations. A household address query illustrates research-oriented spatial exploration. The platform provides a reusable access layer for integrating official address records into research and external applications.
\end{abstract}

\section{Introduction}

The \textit{Cadastro Nacional de Endereços para Fins Estatísticos} (CNEFE) is the official address database maintained by the Brazilian Institute of Geography and Statistics (IBGE). Established in 2005, CNEFE supports the IBGE in planning and executing nationwide census operations \cite{ibge_cnefe}. Its 2022 census edition comprises more than 107 million geocoded address records of households and establishments \cite{ibge_cnefe_release}. In addition to its institutional applications, CNEFE has potential uses in geocoding, geospatial research, and public-policy planning. Despite its institutional relevance, CNEFE's distribution as compressed files requires data preparation, indexing and query infrastructure for interactive access. As summarised in Table~\ref{tab:rev:solution-comparison}, the compared solutions offer either local processing of CNEFE records or HTTP-based geocoding using alternative data sources \cite{geocodebr2025,googleAPI}. To address this gap, this paper presents the design and implementation of a geocoding Application Programming Interface (API) and web Geographic Information System (GIS) for CNEFE. A documented HTTP interface supports common geocoding queries, while the web GIS enables interactive queries and visualisation of retrieved records. The system aims to facilitate efficient, reproducible integration of CNEFE into external applications, with low latency, scalability, transparency and access without usage fees as design requirements.

\begin{table}[ht]
\centering
\caption{Comparison of reference address-data and geocoding solutions.}
\label{tab:rev:solution-comparison}
\small
\begin{tabular}{lcccc}
\hline
\textbf{Criterion} & \textbf{IBGE CNEFE} & \textbf{GeocodeBR}
& \textbf{Google} & \textbf{Nominatim} \\
\hline
Interface
& Bulk files & Software package & HTTP API & HTTP API \\
Data source
& CNEFE & CNEFE & Provider data & OpenStreetMap \\
Access model
& Download & Local processing & Managed service & Hosted/self-hosted \\
Service fees
& None & None & Usage-based & Provider-dependent \\
\hline
\end{tabular}
\end{table}

\section{Related work}

Research on Brazilian geocoding has examined result quality and the use of official address data. Davis Jr. and de Alencar identify spatial variation in geocoding completeness and positional accuracy \cite{davis2011}, while Salles et al. investigate discrepancies between CNEFE and municipal coordinates in selected Belo Horizonte records \cite{salles2025}. These studies highlight the distinction between successful address matching and positional accuracy. GIS platforms and web APIs provide complementary precedents for supporting research. StreetNets supports street-network analysis and integration with flood-related data \cite{streetnets2025}. Blanc et al. investigate API standards through a testbed for Switzerland’s national spatial data infrastructure, highlighting the role of standardised interfaces in geospatial interoperability \cite{blanc2022}. Satolo et al. demonstrate API-based access to environmental datasets using deforestation alerts and active-fire hotspots \cite{satolo2023}.

\section{Methodology}

\subsection{System design}

\begin{figure}[ht]
\centering
\includegraphics[width=1\textwidth]{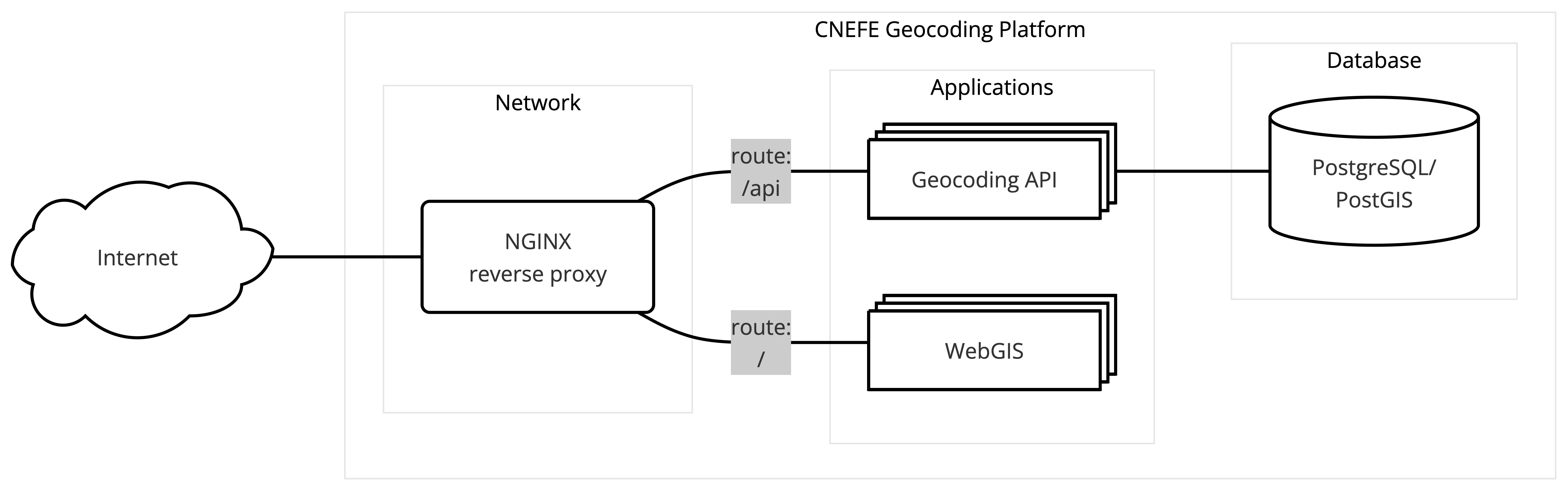}
\caption{Logical architecture of the CNEFE geocoding platform, showing the NGINX reverse proxy, web GIS, Geocoding API and PostgreSQL/PostGIS database.}
\label{fig:1}
\end{figure}

The architecture in Figure~\ref{fig:1} comprises a web GIS, a stateless Go HTTP API and a PostgreSQL/PostGIS database. NGINX acts as a reverse proxy by routing requests to the web GIS (\texttt{/}) and API (\texttt{/api}). In the browser, the web GIS invokes the same endpoints as external clients and displays returned records on an interactive map. The API validates requests and constructs responses, while the database performs textual matching and spatial selection. Stateless processing and read-only queries support horizontal scaling through additional API instances and database read replicas. OpenAPI defines the interface contract, grouping endpoints into \emph{geocoding} (forward and reverse), \emph{search} (area search, identifier lookup, etc.) and \emph{reference} (municipalities, postal codes, etc.). Responses use GeoJSON \texttt{FeatureCollection} objects with point coordinates in longitude--latitude order; feature properties contain CNEFE address components, usage classifications and territorial attributes \cite{ibge_cnefe}. Where applicable, cursor-based pagination uses the unique address identifier. Metadata include counts for the returned page and operation-specific information, such as polygon area or distance from the query coordinate.

\subsection{Spatial and textual indexing}

Spatial queries use a \texttt{geography(Point,4326)} column in the main address table, populated from the original longitude and latitude attributes. This represents locations in WGS~84 format and supports distance calculations in metres \cite{geojson2016}. A \texttt{GiST} index supports proximity and intersection queries. Textual normalisation combines \texttt{unaccent}, case standardisation and punctuation removal. Reference tables store distinct street and locality descriptions, reducing repeated comparisons over duplicate source values. \texttt{GIN} indexes with \texttt{gin\_trgm\_ops} support trigram candidate filtering, while \texttt{similarity} scores candidate matches.

\subsection{Query processing}

\noindent\textbf{Forward geocoding} queries use structured address
components, scoped by state and municipality, with optional postal
code and locality filters. Street matching follows CNEFE's type,
title and name structure \cite{ibge_cnefe}. After normalisation,
a recognised street type in the first token is mapped to its
canonical form and restricts candidate selection; the remaining
title and name undergo trigram matching. Otherwise, the complete
description is compared without a type restriction. Candidates
passing the \texttt{pg\_trgm} similarity prefilter are scored using
\texttt{similarity}; only those attaining the maximum score and
a minimum similarity of 0.4 are retained, including ties. An optional address number further filters records. If multiple
candidates remain and a complement is supplied, full-text ranking
uses \texttt{to\_tsvector}, \texttt{plainto\_tsquery} and
\texttt{ts\_rank} with the \texttt{simple} configuration, accommodating
varying term order. Scores below $10^{-4}$ are discarded, and the
highest-ranked remaining candidates are retained, including ties.
Without a complement, multiple records may remain. Similarity and
ranking scores guide candidate selection rather than providing
calibrated confidence estimates.

\noindent\textbf{Reverse geocoding} queries identify stored points within the requested radius using \texttt{ST\_DWithin} and select the nearest coordinate using the \texttt{<->} operator. Address records sharing this coordinate are retrieved with pagination. On subsequent pages, the coordinate of the address identified by the cursor is reused, bypassing the nearest-neighbour search.

\noindent\textbf{Area search} queries retrieve address points intersecting a supplied \texttt{MultiPolygon}. The \texttt{GiST} index first filters candidates by bounding-box overlap; \texttt{ST\_Intersects} then tests the remaining points against the supplied geometry. Boundary points are included, while points inside holes are excluded. Selected address records are paginated by id.

\section{Usage}

\begin{figure}[ht]
\centering
\includegraphics[width=0.9\textwidth]{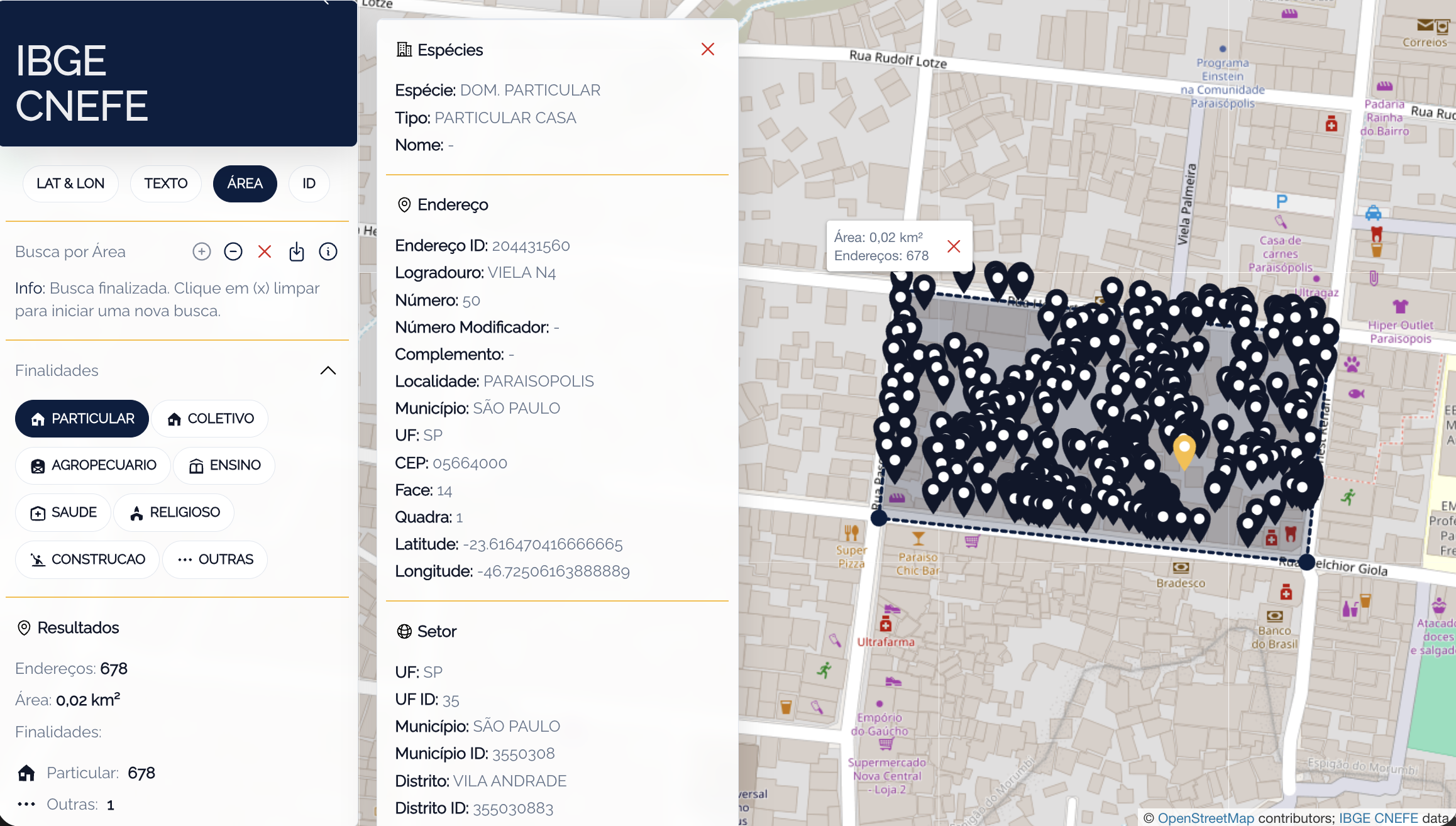}
\caption{Web GIS: Household address records retrieved within a selected block in Paraisópolis, São Paulo, with one record selected for inspection.}
\label{fig:2}
\end{figure}

The following example illustrates how the Geocoding API request and the web GIS interface support spatial queries for research on public-service infrastructure: The question \emph{Which household addresses are recorded within the selected block in Paraisópolis, São Paulo?} is expressed through an area search query with the \texttt{usage=PARTICULAR} filter. The selected polygon is submitted as a GeoJSON \texttt{MultiPolygon} in the request body. GeoJSON coordinates use longitude--latitude order, and each polygon ring repeats its first position at the end \cite{geojson2016}. Figure~\ref{fig:2} shows a selected block near UBS Paraisópolis 1, covering approximately $0.02~\mathrm{km}^{2}$, with 678 returned address records classified as private dwellings. The record at Viela N4, 50 is selected for inspection.

\begin{listing}[ht]
\caption{API area search: HTTP request with the household-use filter for a selected block in Paraisópolis, São Paulo.}
\label{lst:area}
\begin{minted}[bgcolor=LightGray,fontsize=\small,breaklines]{http}
POST /v1/busca/area?usage=PARTICULAR
{
    "type": "MultiPolygon",
    "coordinates": [
        [[
            [-46.7264270, -23.6156309],
            [-46.7265415, -23.6166247],
            [-46.7244945, -23.6168486],
            [-46.7243493, -23.6158408],
            [-46.7264270, -23.6156309]
        ]]
    ]
}
\end{minted}
\end{listing}

\section{Performance}

The platform was deployed on DigitalOcean using the full national CNEFE dataset. PostgreSQL~18 with PostGIS~3.6 runs on a managed database with 4 dedicated vCPUs and 16~GB of RAM. The API runs on an instance with 1 dedicated vCPU and 1~GB of RAM, while NGINX runs on a separate instance with 1 shared vCPU and 512~MB of RAM. The complete database occupies 156~GB. The main address table contains 107,136,351 records and occupies 129~GB, comprising 71~GB of table storage and 58~GB of indexes, including 13~GB for the spatial \texttt{GiST} index. Trigram \texttt{GIN} indexes collectively occupy 136~MB across reference tables containing 3,348,461 rows. 

The preliminary evaluation assessed latency and retrieval correctness
across five spatial workloads, using CNEFE as the reference dataset.
A random sample of 1,000 private-dwelling address records in S\~ao Paulo
municipality provided the anchor points. Reverse geocoding was evaluated
at the original anchor coordinates and at coordinates displaced by
10--50~m in randomly selected directions, both using a 250-metre search
radius. Correctness was assessed by checking whether the returned
records included the anchor address ID for exact queries or a reference
address ID at the nearest eligible coordinate for displaced queries.
The latter was calculated directly from the database before execution.
Area queries used 32-segment polygons approximating 250-metre circular
buffers centred on the anchors. Their returned address IDs were compared
with the expected ordered IDs calculated directly from the database using the same polygon, usage filter and pagination settings. 

Forward geocoding used canonical address fields extracted from the
anchors, including street type, title and name, house number,
complement, locality, postal code, municipality and state, where
available. Informed by research of spelling errors in Brazilian
Portuguese \cite{gimenes2015spelling}, a second workload applied 1-3 deterministic letter omissions, duplications or adjacent
transpositions to one alphabetic word of at least four letters in
the street-name component, preserving all other fields. Eleven
anchors lacked an eligible word for perturbation. Retrieval
correctness required the source address ID to appear in the
returned page for both canonical and perturbed queries.

Workloads were derived from the 1,000 anchors, with forward case counts reduced by perturbation eligibility and the exclusion of missing CEP-related input errors. They were executed sequentially using Postman's Collection Runner, with one excluded initial pass and three measured repetitions. Requests used \texttt{usage=PARTICULAR}, \texttt{limit=100}, \texttt{cursor=0} and \texttt{expand=true}. Response times were measured on the server side using NGINX's \texttt{upstream\_response\_time} metric, covering communication with the API, application processing and database access. Logs were matched to response records through sample identifiers. Table~\ref{tab:performance} summarises the results.

\begin{table}[ht]
\centering
\small
\begin{tabular}{lrrrrrr}
\hline
\textbf{Workload} & \textbf{Requests} & \textbf{Accuracy} &
\textbf{Mean (ms)} & \textbf{Median (ms)} & \textbf{p95 (ms)} \\
\hline
Reverse: exact & 3000 & 100\% & 21.50 & 18.00 & 31.00 \\
Reverse: displaced & 3000 & 100\% & 20.22 & 18.00 & 25.00 \\
Area search & 3000 & 100\% & 360.53 & 356.00 & 439.05 \\
Forward: exact & 2856 & 99.26\% & 515.15 & 502.00 & 673.15 \\
Forward: perturbed & 2826 & 81.74\% & 512.68 & 498.00 & 665.80 \\
\hline
\end{tabular}
\caption{Retrieval correctness and NGINX upstream response times,
excluding the initial pass. Request counts include all analysed
requests; latency statistics include only HTTP~200 responses.}
\label{tab:performance}
\end{table}

Reverse geocoding and area search achieved 100\% retrieval correctness
in the evaluated cases. Canonical forward geocoding achieved 99.26\%;
the seven unsuccessful cases comprised six HTTP~404 responses and
one response returning a different address ID. Street-name
perturbations reduced accuracy to 81.74\%, with success rates of
95.24\%, 80.32\% and 69.55\% for one, two and three applied
operations, respectively. Retrieval success increased with the
recorded similarity between canonical and perturbed street names,
reaching 95.93\% for scores of at least 0.5. Reverse queries had mean response times of approximately 20--22~ms,
compared with 361~ms for area search and approximately 513--515~ms
for successful forward queries. These measurements provide a baseline
for first-page retrieval under sequential execution with a warmed
database cache. Further experiments should assess concurrent workloads,
horizontal scalability and generalisation to other municipalities
and rural areas.

\section{Conclusion}

This paper presented a geocoding API and web GIS that provide a reusable access layer for CNEFE, supporting geospatial research and application development. CNEFE-specific textual matching, indexed spatial queries and a shared GeoJSON interface enable programmatic retrieval and interactive exploration of official address records. Evaluation against over 107 million records established a preliminary performance baseline across five sequential retrieval workloads. Future work includes benchmarking performance under concurrent workloads and evaluating forward-geocoding accuracy against validated reference data. The usage example connects a research question to an API request and map-based inspection. These results demonstrate the platform's functional integration and establish a preliminary performance baseline. Future work should assess concurrent workloads, evaluate horizontal scalability and validate forward-geocoding accuracy against independent reference data.

\section{Availability}

A demo of the platform uses CNEFE data from S\~ao Carlos, a university
and research hub in S\~ao Paulo state. The web GIS and interactive API
documentation are available at \url{https://cnefe.andreperez.tech}
and \url{https://cnefe.andreperez.tech/api/v1/docs/swagger},
respectively. The demo will remain available until IBGE's official
release, planned for the first half of 2027. Rate-limiting policies,
terms and conditions of use, and documentation addressing data
protection under Brazil's General Data Protection Law (LGPD) will accompany the official release.

\section{Acknowledgments}

The authors would like to thank the United Nations Development Programme (UNDP) for the financial support provided through Project BRA/23/023 - \textit{Brasil Na Terceira Década Do Século XXI: A Disseminação Dos Resultados Do 13° Censo Demográfico Do País}, under call for proposals 043/2025.

\bibliographystyle{sbc}
\bibliography{sbc-template}

\begin{thebibliography}{}

\bibitem[Blanc et~al. 2022]{blanc2022}
Blanc, N., Cannata, M., Collombin, M., Ertz, O., Giuliani, G., and Ingensand, J. (2022).
\newblock {OGC API} state of play - a practical testbed for the national spatial data infrastructure in {Switzerland}.
\newblock {\em The International Archives of the Photogrammetry, Remote Sensing and Spatial Information Sciences}, XLVIII-4/W1-2022:59--65.

\bibitem[Butler et~al. 2016]{geojson2016}
Butler, H., Daly, M., Doyle, A., Gillies, S., Hagen, S., and Schaub, T. (2016).
\newblock The {GeoJSON} format.
\newblock RFC 7946, Internet Engineering Task Force.
\newblock Available at: \url{https://www.rfc-editor.org/rfc/rfc7946}.

\bibitem[Davis and de~Alencar 2011]{davis2011}
Davis, Jr., C.~A. and de~Alencar, R.~O. (2011).
\newblock Evaluation of the quality of an online geocoding resource in the context of a large {Brazilian} city.
\newblock {\em Transactions in GIS}, 15(6):851--868.

\bibitem[Gimenes et~al. 2015]{gimenes2015spelling}
Gimenes, P.~A., Roman, N.~T., and Carvalho, A. M. B.~R. (2015).
\newblock {S}quibs: Spelling error patterns in {B}razilian {P}ortuguese.
\newblock {\em Computational Linguistics}, 41(1):175--183.

\bibitem[{Google} 2026]{googleAPI}
{Google} (2026).
\newblock Reverse geocoding (address lookup) request and response.
\newblock Available at: \url{https://developers.google.com/maps/documentation/geocoding/guides-v3/requests-reverse-geocoding}.

\bibitem[{IBGE} 2019]{ibge_cnefe}
{IBGE} (2019).
\newblock Padrão de registro de endereços.
\newblock Manual, IBGE.
\newblock Available at: \url{https://biblioteca.ibge.gov.br/visualizacao/livros/liv101639.pdf}.

\bibitem[{IBGE} 2024]{ibge_cnefe_release}
{IBGE} (2024).
\newblock {IBGE} divulga microdados do {Cadastro Nacional de Endereços para Fins Estatísticos - CNEFE} oriundos do censo demográfico 2022.

\bibitem[Pereira and Herszenhut 2025]{geocodebr2025}
Pereira, R. H.~M. and Herszenhut, D. (2025).
\newblock {geocodebr}: Geolocalização de endereços brasileiros.
\newblock Available at: \url{https://github.com/ipea/geocodebr}.

\bibitem[Salles et~al. 2025]{salles2025}
Salles, D.~B., Liuth, T.~A., Kinukawa, K.~M., Soares, A. L.~A., Silva, R. C.~P., and Carneiro, T.~S. (2025).
\newblock Qualitative analysis of the 2022 census geolocation.
\newblock In {\em Proceedings {XXV GEOINFO}}.

\bibitem[Satolo et~al. 2023]{satolo2023}
Satolo, L., Vinhas, L., Arcanjo, J., Kulikova, T., and Junqueira, R. (2023).
\newblock Exploring the {OGC API} features standard to access environmental databases.
\newblock In {\em Proceedings {XXIV GEOINFO}}, pages 328--333.

\bibitem[Soares et~al. 2025]{streetnets2025}
Soares, G.~G., Carvalho, L.~M., and Santos, L. B.~L. (2025).
\newblock {StreetNets} - a tool for network analysis on street maps.
\newblock In {\em Proceedings {XXV GEOINFO}}.

\end{thebibliography}

\end{document}